\documentclass[11pt]{amsart}

\usepackage{latexsym} 
\usepackage{amsmath} 
\usepackage{epsfig}
\usepackage{amssymb}
\usepackage{enumerate}
\usepackage{xcolor}
\usepackage{graphicx}
\usepackage{hyperref}

\usepackage[normalem]{ulem}
\usepackage{booktabs}

\newtheorem{theorem}{Theorem}[section]

\newtheorem{lemma}[theorem]{Lemma}

\newtheorem{corollary}[theorem]{Corollary}
\newtheorem{proposition}[theorem]{Proposition}

\newcommand{\cE}{{\mathcal E}}

\newcommand{\cN}{{\mathcal N}}
\newcommand{\cP}{{\mathcal P}}
\newcommand{\cQ}{{\mathcal Q}}

\newcommand{\cS}{{\mathcal S}}
\newcommand{\cT}{{\mathcal T}} 

\newcommand{\orch}{{\rm or}}
\newcommand{\tc}{{\rm tc}}
\newcommand{\n}{{\rm n}}

\title[Cherry-picking sequences]{Unlocking Minimum Hybridisation Numbers with Cherry-Picking Sequences}

\author{Magnus Bordewich, Simone Linz, Charles Semple} 

\thanks{The second and third authors were supported by the New Zealand Marsden Fund from
Government funding, administered by the Royal Society Te Ap\=arangi New Zealand.}

\address{Department of Computer Science, Durham University, United Kingdom}
\email{m.j.r.bordewich@durham.ac.uk}

\address{School of Computer Science, University of Auckland, Auckland, New Zealand}
\email{s.linz@auckland.ac.nz}

\address{School of Mathematics and Statistics, University of Canterbury, Christchurch, New Zealand}
\email{charles.semple@canterbury.ac.nz}


\date{\today}
 
\begin{document}

\begin{abstract}
One of the earliest combinatorial problems stated in the context of reconstructing phylogenetic networks is {\sc Minimum Hybridisation}. For a given set of rooted phylogenetic trees, this problem asks to compute a rooted phylogenetic network that simultaneously embeds each tree in the set and, amongst all such networks, minimises the number of reticulation events. While the early approaches to solve {\sc Minimum Hybridisation} were limited to two phylogenetic trees, the situation changed in 2013 with the introduction of cherry-picking sequences. Since then, characterisations in terms of cherry-picking sequences have been established for {\sc Minimum Hybridisation} that, instead of minimising the  number of reticulation events amongst all rooted phylogenetic networks, restrict the search space to subclasses of phylogenetic networks such as tree-child or normal. This paper adds to the canon of knowledge of cherry-picking sequences in two ways. First, we give a characterisation of {\sc Minimum Hybridisation} for the class of orchard networks, which is the maximal class of rooted phylogenetic networks that can be associated with (complete) cherry-picking sequences.  Second, we show how previous characterisations of {\sc Minimum Hybridisation} for the classes of tree-child and normal networks can be refined to give analogous characterisations for the subclasses of tree-child and normal networks where, for integers $t\ge 2$, the in-degree of the reticulation vertices in such a phylogenetic network is bounded above by $t$. In particular, this last result characterises {\sc Minimum Hybridisation} for the class of binary tree-child networks. 
\end{abstract}

\maketitle

%%%%%%%%%%%%%%%%%%%%%%%%%
\section{Introduction}
%%%%%%%%%%%%%%%%%%%%%%%%%

Evolution is usually thought of as a treelike process. However, although at the level of genes evolution is typically treelike, at the species level it is much more complex. This is because of reticulate (non-treelike) processes such as lateral gene transfer and hybridisation. Thus the ancestral history of a set of present-day species is often more accurately represented by a phylogenetic network rather than a phylogenetic tree~\cite{doo99}. 

Assuming the evolution of an individual gene is treelike, a phylogenetic network is often viewed as an amalgamation of gene trees. Taking this viewpoint, a basic problem is the following:

\noindent {\sc Minimum Hybridisation} \\
\noindent {\bf Instance.} A set $\cP$ of rooted phylogenetic $X$-trees and a class $\Theta$ of phylogenetic networks on $X$. \\
\noindent {\bf Question.} Does there exist a phylogenetic network in $\Theta$ that displays (embeds) each of the rooted phylogenetic trees in $\cP$ and, if so, amongst all such phylogenetic networks in $\Theta$, what is the minimum number of reticulation events needed for such an embedding? 

\noindent Intuitively, {\sc Minimum Hybridisation} is asking how many reticulation events are needed to explain the conflicting topologies of the (gene) trees in $\cP$. 
In this context, the number of reticulation events of a phylogenetic network is equal to the sum of the in-degree minus one over all vertices whose in-degree is at least two. We make this more precise in the next section.
When $\cP$ consists of two rooted binary phylogenetic $X$-trees and $\Theta$ is the class of all rooted phylogenetic networks on $X$, the problem can be characterised in terms of  agreement forests~\cite{bar05}. This characterisation was instrumental in showing that, even for two rooted binary phylogenetic $X$-trees, {\sc Minimum Hybridisation} is NP-hard~\cite{bor07a} but, for this particular instance, the problem is also fixed-parameter tractable~\cite{bor07b}. However, to date, using  agreement forests to characterise {\sc Minimum Hybridisation} is restricted to $|\cP|=2$ with some progress for $|\cP|=3$~\cite{iersel16}.

To circumvent this restriction, cherry-picking sequences were introduced in~\cite{hum13} to characterise a certain instance of {\sc Minimum Hybridisation} for when $|\cP|\ge 2$. In particular, cherry-picking sequences were used to characterise the instance of when $\cP$ is a set of rooted binary phylogenetic $X$-trees and $\Theta$ is the class of temporal tree-child networks on $X$. Loosely speaking, a cherry-picking sequence for an arbitrarily sized set $\cP$ of rooted phylogenetic $X$-trees and a class $\Theta$ of phylogenetic networks on $X$ is a sequence of ordered pairs 
of elements in $X$. The sequence is constructed iteratively by selecting, subject to some constraints that depend on $\Theta$, an ordered pair, $(a, b)$ say, and deleting (``picking'') $a$ in every tree in which $a$ and $b$ have the same parent ($\{a,b\}$ is a ``cherry''). Continuing in this way, either the trees in $\cP$ are eventually reduced to a single vertex labelled by an element in $X$, in which case, the sequence ``completes'' and there exists a phylogenetic network in $\Theta$ that embeds each tree in $\cP$ or, if there is no such completing sequence, then there is no phylogenetic network in $\Theta$ that embeds each tree in $\cP$. Moreover, each completed sequence has an associated weight. The smaller the weight, the smaller the number of reticulations required to embed each of the trees in $\cP$ in a phylogenetic network in $\Theta$. Formal definitions of cherry-picking sequences and all other concepts mentioned here are given in Section~\ref{sec:prelim}.

To date, cherry-picking sequences have been shown to characterise the following instances of {\sc Minimum Hybridisation}:
\begin{enumerate}[(I)]
\item $\cP$ is a set of rooted binary phylogenetic $X$-trees and $\Theta$ is the class of temporal tree-child networks on $X$~\cite{hum13}. 

\item $\cP$ is a set of rooted phylogenetic $X$-trees and $\Theta$ is the class of tree-child networks on $X$~\cite{linz19}.

\item $\cP$ is a set of rooted phylogenetic $X$-trees and $\Theta$ is the class of normal networks on $X$~\cite{bor26}.
\end{enumerate} 
For each of (I)--(III), there is no restriction on the in-degree of a reticulation in the resulting $\Theta$ network. Practical parameterised algorithms for solving {\sc Minimum Hybridisation} for (I) and (II), where $\cP$ is a set of rooted binary phylogenetic $X$-trees have been implemented~\cite{bor22, ier22}. Both algorithms rely on their respective characterisations in terms of cherry-picking sequences. More recently, these sequences have also been used to design heuristics for {\sc Minimum Hybridisation} that are based on ideas from machine learning~\cite{ber23,ber24,jul25}.

In addition to characterising instances of {\sc Minimum Hybridisation}, cherry-picking sequences have been used in a variety of other ways. These include showing that the computational problem {\sc Network Containment} is solvable in linear time for tree-child networks~\cite{jan21}, defining and computing distances between phylogenetic networks~\cite{lan23,lan26,lan24}, establishing that the decision problem of whether two rooted binary phylogenetic $X$-trees can be embedded in a binary temporal tree-child network on $X$ is NP-hard~\cite{doe19},  studying vector representations of rooted binary phylogenetic trees~\cite{lin26}, and generating all rooted binary phylogenetic networks that belong to certain classes for a fixed number of leaves and reticulation events~\cite{cardona24}. Beyond rooted phylogenetic trees and networks, cherry-picking sequences have also been defined for a class of unrooted phylogenetic networks~\cite{dempsey}, and have played a pivotal  role in characterising a particular class of semi-directed networks, which are phylogenetic networks with directed and undirected edges~\cite{holtgrefe26}, and in characterising the tree bisection and reconnection distance between two unrooted binary phylogenetic trees~\cite{hub25}.

With this background in hand, we now describe the main results of this paper. Cherry-picking sequences are canonically associated with a certain class of phylogenetic networks. In particular, the class of networks that can be reduced to a single vertex by iteratively applying one of the two following operations:
\begin{enumerate}[1.]
\item deleting a leaf of a cherry, and suppressing any resulting degree-two vertex or deleting the root if it now has out-degree one, and

\item deleting the reticulation edge of a reticulated cherry (i.e., two leaves whose parents, one of which being a reticulation, are joined by an edge) and suppressing any resulting degree-two vertices.
\end{enumerate}
The class of all phylogenetic networks that can be reduced in this way is the class of orchard networks.\ This class was formally introduced in~\cite{erd19} and~\cite{jan21}, and the classes of tree-child networks and normal networks, introduced in~\cite{cardona09} and~\cite{wil10}, respectively, are (proper) subclasses of orchard networks. The reason for this canonical association is that if a cherry-picking sequence completes, then by reversing the sequence we can construct a phylogenetic network $\cN$ in $\Theta$ that embeds each of the trees in~$\cP$ based on cherries and reticulated cherries. Furthermore, the constructed phylogenetic network $\cN$ has the number of reticulations events corresponding to the weight of the sequence. Since the class of orchard networks is the universal class for this association, it is natural to ask whether a cherry-picking sequence characterisation exists for {\sc Minimum Hybridisation} when $\Theta$ is the class of orchard networks? Posed in~\cite[page 225]{jul25}, the main result of this paper provides an affirmative answer to this question.

For a set $\cP$ of rooted phylogenetic $X$-trees, it has long been known that if $|\cP|=2$, then there always exists a binary tree-child network that embeds the two trees in $\cP$~\cite{bar05,hum13}. However, if $|\cP|\ge 3$, then a simple counting argument shows that there may not be a binary tree-child network that embeds each tree in $\cP$. In the second half of the paper, we use cherry-picking sequences to characterise sets of rooted phylogenetic trees for which there exists a binary tree-child network that embeds each tree in the set. We do this by modifying the characterisation for (II).  In fact, the new characterisation is more general as it characterises, for all $t\ge 2$, when each tree in $\cP$ can be embedded in a tree-child network in which each (reticulation) vertex has in-degree at most $t$. Note that, regardless of $\cP$, by allowing an arbitrarily high in-degree, there is always a tree-child network that embeds each tree in $\cP$~\cite{linz19}.  
Lastly, the related computational problem of deciding whether there is a binary tree-child network that embeds each tree in $\cP$ can be determined in polynomial time, a question raised in~\cite{dagstuhl}, remains open.

The paper is organised as follows. The next section contains preliminaries that are used throughout the paper. In Section~\ref{sec:orchard}, we establish a cherry-picking sequence characterisation of {\sc Minimum Hybridisation} for when $\Theta$ is the class of orchard networks. For any integer $t\geq 2$, we modify the characterisation for (II) to establish a cherry-picking sequence characterisation of {\sc Minimum Hybridisation} for when $\Theta$ is the class of tree-child networks whose (reticulation) vertices have in-degree at most $t$  in Section~\ref{sec:t-ary} and use this new characterisation to show that there exist three rooted binary phylogenetic trees that cannot be simultaneously displayed by a binary tree-child network. Furthermore, we discuss how this modification to the characterisation of (II) also applies to characterising {\sc Minimum Hybridisation} for the class of normal networks whose (reticulation) vertices have in-degree at most $t$.

%%%%%%%%%%%%%%%%%%%%%%%%%
\section{Preliminaries}\label{sec:prelim}
%%%%%%%%%%%%%%%%%%%%%%%%%

Throughout the paper, $X$ denotes a non-empty finite set. 

\noindent {\bf Phylogenetic trees and networks.} A {\it rooted phylogenetic network $\cN$ on $X$} is a rooted acyclic digraph with no parallel edges that satisfies the following properties:
\begin{enumerate}[(i)]
\item the unique root has out-degree at least two,
\item a vertex of out-degree zero has in-degree one, and the set of vertices of out-degree zero is $X$, and
\item all other vertices have either in-degree one and out-degree at least two, or in-degree at least two and out-degree one.
\end{enumerate}
For technical reasons, if $|X|=1$, we allow $\cN$ to consist of the single vertex in~$X$. The set $X$ is the {\it leaf set} of $\cN$ and the vertices in $X$ are called {\it leaves}. A vertex of in-degree one and out-degree at least two is a {\em tree vertex}, whereas a vertex of in-degree at least two and out-degree one is a {\em reticulation}. The edges directed into a reticulation are {\em reticulation edges}; all other edges are {\em tree edges}. Edges incident with a leaf are also called {\em pendant edges}. For all integers $t\ge 2$, we say that $\cN$ is {\it $t$-ary} if each reticulation has in-degree at most $t$. Additionally, $\cN$ is {\em $(2, t)$-ary} if either $|X|=1$ or $\cN$ is $t$-ary and the root and each tree vertex has out-degree two. Thus $\cN$ is $(2, 2)$-ary or, equivalently, {\it binary} if either $|X|=1$ or the root and each tree vertex has out-degree two and each reticulation has in-degree two.  We note that a rooted phylogenetic network that is $(2, t)$-ary is sometimes referred to as a {\it semi-binary} network in the literature. A {\it rooted  phylogenetic $X$-tree $\cT$} is a phylogenetic network on $X$ with no reticulations. Since all phylogenetic networks and trees are rooted throughout this paper, we refer to a rooted phylogenetic network, as a {\it phylogenetic network} and to a rooted phylogenetic tree as a {\it phylogenetic tree}.

Let $(u, v)$ be an edge in a phylogenetic network $\cN$. Then $u$ is a {\it parent} of $v$, and $v$ is a {\it child} of $u$. Furthermore, for a leaf $x$ of $\cN$, we denote by $p_x$ the unique parent of $x$ in $\cN$.

Let $\cN$ and $\cN'$ be two phylogenetic networks on $X$ with vertex sets $V$ and $V'$, respectively. We say that $\cN$ and $\cN'$ are {\it isomorphic} if there exists a bijection $\phi: V\rightarrow V'$ with $\phi(x)=x$ for all $x\in X$ and $(u, v)$ is an edge in~$\cN$ if and only if $(\phi(u), \phi(v))$ is an edge in~$\cN'$ for all $u, v\in V$. If $\cN$ and $\cN'$ are isomorphic, we write $\cN\cong \cN'$. 

Lastly, let $\cN$ be a phylogenetic network with vertex set $V$ and root $\rho$. The {\it hybridisation number} 
of $\cN$, denoted $h(\cN)$, is the value
$$h(\cN)=\sum_{v\in V-\{\rho\}} \left(d^-(v)-1\right),$$
where $d^-(v)$ denotes the in-degree of $v$. Observe that if $\cN$ is a phylogenetic tree, then $h(\cN)=0$ and, if $\cN$ is binary, then $h(\cN)$ is the number of reticulations in $\cN$.

Turning to phylogenetic trees, let $\cT$ be a phylogenetic $X$-tree, and let $X'$ be a subset of $X$. The {\it minimal  subtree} of $\cT$ that connects all the leaves in $X'$ is denoted by $\cT(X')$. Furthermore, the {\it restriction of $\cT$ to $X'$}, denoted by~$\cT|X'$, is the phylogenetic $X'$-tree obtained from $\cT(X')$ by suppressing all vertices of in-degree one and out-degree one. 

\noindent {\bf Cherries and reticulated cherries.} Let $\cN$ be a phylogenetic network on~$X$, and let $x$ and $y$ be two distinct elements in $X$. If $p_x=p_y$, then $\{x, y\}$ is a {\it cherry} of $\cN$. For the purposes of this paper, we typically distinguish the leaves in a cherry, in which case we write $\{x, y\}$ as the ordered pair $(x, y)$ depending on the roles of $x$ and $y$. Moreover, if $(p_y, p_x)$ is an edge in $\cN$ and $p_x$ is a reticulation, then $(x, y)$ is a {\it reticulated cherry} of $\cN$.

We next define two operations that reduce cherries and reticulated cherries in phylogenetic networks (and phylogenetic trees). Let $\cN$ be a phylogenetic network on~$X$ and let $x, y\in X$. First, suppose that $\{x, y\}$ is a cherry in~$\cN$. Then {\it reducing $(x, y)$} is the operation of deleting $x$, and suppressing $p_x$ if it now has in-degree one and out-degree one and deleting $p_x$ if it is the root of $\cN$ and now has out-degree one. Second, suppose that $(x, y)$ is a reticulated cherry in $\cN$. Then {\it reducing $(x, y)$} is the operation of deleting $(p_y, p_x)$, suppressing $p_y$ if it now has in-degree one and out-degree one, and suppressing $p_x$  if it now has in-degree one and out-degree one.

\begin{figure}[t]
\centering
\scalebox{1.2}{
\begin{picture}(0,0)%
\includegraphics{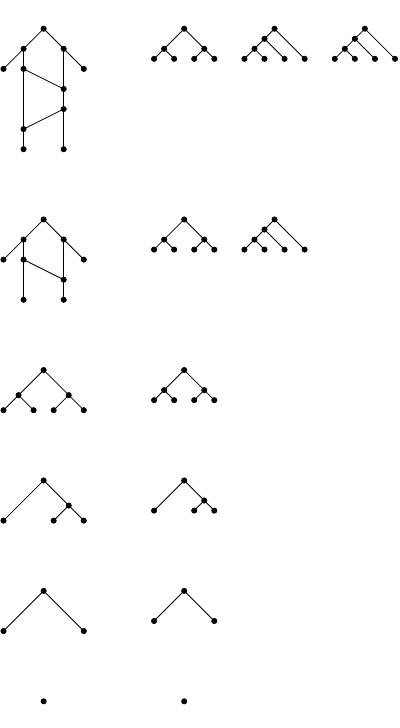}%
\end{picture}%
\setlength{\unitlength}{3522sp}%
\begin{picture}(0,0)%
\includegraphics{orchard-sequence.pdf}%
\end{picture}%
\setlength{\unitlength}{3522sp}%
\begin{picture}(3572,6507)(330,-11182)
%  c 
\put(721,-10816){\makebox(0,0)[b]{\smash{\fontsize{7}{8.4}\usefont{T1}{ptm}{m}{n}$\cN_5$}}}
\put(721,-11131){\makebox(0,0)[b]{\smash{\fontsize{7}{8.4}\usefont{T1}{ptm}{m}{n}$2$}}}
\put(361,-5461){\makebox(0,0)[b]{\smash{\fontsize{7}{8.4}\usefont{T1}{ptm}{m}{n}$1$}}}
\put(541,-6181){\makebox(0,0)[b]{\smash{\fontsize{7}{8.4}\usefont{T1}{ptm}{m}{n}$2$}}}
\put(901,-6181){\makebox(0,0)[b]{\smash{\fontsize{7}{8.4}\usefont{T1}{ptm}{m}{n}$3$}}}
\put(1081,-5461){\makebox(0,0)[b]{\smash{\fontsize{7}{8.4}\usefont{T1}{ptm}{m}{n}$4$}}}
%  c 
\put(721,-4786){\makebox(0,0)[b]{\smash{\fontsize{7}{8.4}\usefont{T1}{ptm}{m}{n}$\cN_0$}}}
\put(3061,-7081){\makebox(0,0)[b]{\smash{\fontsize{7}{8.4}\usefont{T1}{ptm}{m}{n}$4$}}}
\put(2521,-7081){\makebox(0,0)[b]{\smash{\fontsize{7}{8.4}\usefont{T1}{ptm}{m}{n}$2$}}}
\put(2701,-7081){\makebox(0,0)[b]{\smash{\fontsize{7}{8.4}\usefont{T1}{ptm}{m}{n}$3$}}}
\put(2881,-7081){\makebox(0,0)[b]{\smash{\fontsize{7}{8.4}\usefont{T1}{ptm}{m}{n}$1$}}}
\put(1711,-7081){\makebox(0,0)[b]{\smash{\fontsize{7}{8.4}\usefont{T1}{ptm}{m}{n}$1$}}}
\put(1891,-7081){\makebox(0,0)[b]{\smash{\fontsize{7}{8.4}\usefont{T1}{ptm}{m}{n}$2$}}}
\put(2071,-7081){\makebox(0,0)[b]{\smash{\fontsize{7}{8.4}\usefont{T1}{ptm}{m}{n}$3$}}}
\put(2251,-7081){\makebox(0,0)[b]{\smash{\fontsize{7}{8.4}\usefont{T1}{ptm}{m}{n}$4$}}}
\put(1981,-11131){\makebox(0,0)[b]{\smash{\fontsize{7}{8.4}\usefont{T1}{ptm}{m}{n}$2$}}}
%  c 
\put(1981,-10816){\makebox(0,0)[b]{\smash{\fontsize{7}{8.4}\usefont{T1}{ptm}{m}{n}$\cP_5$}}}
\put(1711,-10411){\makebox(0,0)[b]{\smash{\fontsize{7}{8.4}\usefont{T1}{ptm}{m}{n}$2$}}}
\put(2251,-10411){\makebox(0,0)[b]{\smash{\fontsize{7}{8.4}\usefont{T1}{ptm}{m}{n}$4$}}}
\put(1711,-9421){\makebox(0,0)[b]{\smash{\fontsize{7}{8.4}\usefont{T1}{ptm}{m}{n}$2$}}}
\put(2071,-9421){\makebox(0,0)[b]{\smash{\fontsize{7}{8.4}\usefont{T1}{ptm}{m}{n}$3$}}}
\put(2251,-9421){\makebox(0,0)[b]{\smash{\fontsize{7}{8.4}\usefont{T1}{ptm}{m}{n}$4$}}}
\put(1711,-8431){\makebox(0,0)[b]{\smash{\fontsize{7}{8.4}\usefont{T1}{ptm}{m}{n}$1$}}}
\put(1891,-8431){\makebox(0,0)[b]{\smash{\fontsize{7}{8.4}\usefont{T1}{ptm}{m}{n}$2$}}}
\put(2071,-8431){\makebox(0,0)[b]{\smash{\fontsize{7}{8.4}\usefont{T1}{ptm}{m}{n}$3$}}}
\put(2251,-8431){\makebox(0,0)[b]{\smash{\fontsize{7}{8.4}\usefont{T1}{ptm}{m}{n}$4$}}}
\put(3331,-5371){\makebox(0,0)[b]{\smash{\fontsize{7}{8.4}\usefont{T1}{ptm}{m}{n}$2$}}}
\put(3511,-5371){\makebox(0,0)[b]{\smash{\fontsize{7}{8.4}\usefont{T1}{ptm}{m}{n}$3$}}}
\put(3871,-5371){\makebox(0,0)[b]{\smash{\fontsize{7}{8.4}\usefont{T1}{ptm}{m}{n}$1$}}}
\put(3691,-5371){\makebox(0,0)[b]{\smash{\fontsize{7}{8.4}\usefont{T1}{ptm}{m}{n}$4$}}}
\put(3061,-5371){\makebox(0,0)[b]{\smash{\fontsize{7}{8.4}\usefont{T1}{ptm}{m}{n}$4$}}}
\put(2521,-5371){\makebox(0,0)[b]{\smash{\fontsize{7}{8.4}\usefont{T1}{ptm}{m}{n}$2$}}}
\put(2701,-5371){\makebox(0,0)[b]{\smash{\fontsize{7}{8.4}\usefont{T1}{ptm}{m}{n}$3$}}}
\put(2881,-5371){\makebox(0,0)[b]{\smash{\fontsize{7}{8.4}\usefont{T1}{ptm}{m}{n}$1$}}}
\put(1711,-5371){\makebox(0,0)[b]{\smash{\fontsize{7}{8.4}\usefont{T1}{ptm}{m}{n}$1$}}}
\put(1891,-5371){\makebox(0,0)[b]{\smash{\fontsize{7}{8.4}\usefont{T1}{ptm}{m}{n}$2$}}}
\put(2071,-5371){\makebox(0,0)[b]{\smash{\fontsize{7}{8.4}\usefont{T1}{ptm}{m}{n}$3$}}}
\put(2251,-5371){\makebox(0,0)[b]{\smash{\fontsize{7}{8.4}\usefont{T1}{ptm}{m}{n}$4$}}}
%  c 
\put(1981,-9826){\makebox(0,0)[b]{\smash{\fontsize{7}{8.4}\usefont{T1}{ptm}{m}{n}$\cP_4$}}}
%  c 
\put(1981,-8836){\makebox(0,0)[b]{\smash{\fontsize{7}{8.4}\usefont{T1}{ptm}{m}{n}$\cP_3$}}}
%  c 
\put(1981,-7846){\makebox(0,0)[b]{\smash{\fontsize{7}{8.4}\usefont{T1}{ptm}{m}{n}$\cP_2$}}}
%  c 
\put(2386,-6496){\makebox(0,0)[b]{\smash{\fontsize{7}{8.4}\usefont{T1}{ptm}{m}{n}$\cP_1$}}}
%  c 
\put(2791,-4786){\makebox(0,0)[b]{\smash{\fontsize{7}{8.4}\usefont{T1}{ptm}{m}{n}$\cP_0$}}}
\put(361,-9511){\makebox(0,0)[b]{\smash{\fontsize{7}{8.4}\usefont{T1}{ptm}{m}{n}$2$}}}
\put(1081,-9511){\makebox(0,0)[b]{\smash{\fontsize{7}{8.4}\usefont{T1}{ptm}{m}{n}$4$}}}
%  c 
\put(721,-8836){\makebox(0,0)[b]{\smash{\fontsize{7}{8.4}\usefont{T1}{ptm}{m}{n}$\cN_3$}}}
\put(811,-9511){\makebox(0,0)[b]{\smash{\fontsize{7}{8.4}\usefont{T1}{ptm}{m}{n}$3$}}}
\put(361,-10501){\makebox(0,0)[b]{\smash{\fontsize{7}{8.4}\usefont{T1}{ptm}{m}{n}$2$}}}
\put(1081,-10501){\makebox(0,0)[b]{\smash{\fontsize{7}{8.4}\usefont{T1}{ptm}{m}{n}$4$}}}
%  c 
\put(721,-9826){\makebox(0,0)[b]{\smash{\fontsize{7}{8.4}\usefont{T1}{ptm}{m}{n}$\cN_4$}}}
%  c 
\put(1981,-5551){\makebox(0,0)[b]{\smash{\fontsize{7}{8.4}\usefont{T1}{ptm}{m}{n}$\cT_{0,1}$}}}
%  c 
\put(2791,-5551){\makebox(0,0)[b]{\smash{\fontsize{7}{8.4}\usefont{T1}{ptm}{m}{n}$\cT_{0,2}$}}}
%  c 
\put(3601,-5551){\makebox(0,0)[b]{\smash{\fontsize{7}{8.4}\usefont{T1}{ptm}{m}{n}$\cT_{0,3}$}}}
%  c 
\put(1981,-7261){\makebox(0,0)[b]{\smash{\fontsize{7}{8.4}\usefont{T1}{ptm}{m}{n}$\cT_{1,1}$}}}
%  c 
\put(2791,-7261){\makebox(0,0)[b]{\smash{\fontsize{7}{8.4}\usefont{T1}{ptm}{m}{n}$\cT_{1,2}$}}}
%  c 
\put(2386,-8206){\makebox(0,0)[lb]{\smash{\fontsize{7}{8.4}\usefont{T1}{ptm}{m}{n}$\cT_{2,1}$}}}
\put(361,-7171){\makebox(0,0)[b]{\smash{\fontsize{7}{8.4}\usefont{T1}{ptm}{m}{n}$1$}}}
\put(1081,-7171){\makebox(0,0)[b]{\smash{\fontsize{7}{8.4}\usefont{T1}{ptm}{m}{n}$4$}}}
%  c 
\put(721,-6496){\makebox(0,0)[b]{\smash{\fontsize{7}{8.4}\usefont{T1}{ptm}{m}{n}$\cN_1$}}}
\put(541,-7531){\makebox(0,0)[b]{\smash{\fontsize{7}{8.4}\usefont{T1}{ptm}{m}{n}$2$}}}
\put(901,-7531){\makebox(0,0)[b]{\smash{\fontsize{7}{8.4}\usefont{T1}{ptm}{m}{n}$3$}}}
\put(361,-8521){\makebox(0,0)[b]{\smash{\fontsize{7}{8.4}\usefont{T1}{ptm}{m}{n}$1$}}}
\put(1081,-8521){\makebox(0,0)[b]{\smash{\fontsize{7}{8.4}\usefont{T1}{ptm}{m}{n}$4$}}}
%  c 
\put(721,-7846){\makebox(0,0)[b]{\smash{\fontsize{7}{8.4}\usefont{T1}{ptm}{m}{n}$\cN_2$}}}
\put(631,-8521){\makebox(0,0)[b]{\smash{\fontsize{7}{8.4}\usefont{T1}{ptm}{m}{n}$2$}}}
\put(811,-8521){\makebox(0,0)[b]{\smash{\fontsize{7}{8.4}\usefont{T1}{ptm}{m}{n}$3$}}}
\end{picture}%
}
\caption{Left: A sequence of orchard networks $\cN_0,\cN_1,\ldots,\cN_5$ such that, for each $i\in\{1,2,\ldots,5\}$, the network $\cN_i$ can be obtained from $\cN_{i-1}$ by reducing a cherry or reticulated cherry. Right: For each $i\in\{0,1,2,\ldots,5\}$, the set $\cP_i$ of phylogenetic trees that are displayed by $\cN_i$.}
\label{fig:orchard-sequence}
\end{figure}

Now let $\cN$ be a phylogenetic network on $X$, and let
$$\cN=\cN_0,\cN_1,\cN_2,\ldots,\cN_s$$
be a sequence of  phylogenetic networks such that, for each $i\in\{1, 2, \ldots, s\}$, the phylogenetic network $\cN_i$ is 
obtained from $\cN_{i-1}$ by reducing the cherry or reticulated cherry $(x_i, y_i)$, where $x_i$ and $y_i$ are two leaves in $\cN_{i-1}$. Then
$$\sigma=(x_1, y_1), (x_2, y_2), \ldots, (x_s, y_s)$$
is called a {\it cherry-picking sequence} for $\cN$. Moreover, $\sigma$ is {\it complete} if $\cN_s$ is a single vertex, in which case $s=(|X|-1)+h(\cN)$ since each reduction of a cherry or a reticulated cherry deletes either a leaf or a reticulation edge. As an example, $\sigma=(2,3),(3,2),(1,2),(3,4),(4,2)$ is a complete cherry-picking sequence for the phylogenetic network $\cN_0$ shown in Figure~\ref{fig:orchard-sequence}. Furthermore, for each $i\in\{1,2,\ldots,5\}$, the phylogenetic network $\cN_i$ that is shown in the same figure is obtained from $\cN_{i-1}$ by reducing the $i$-th ordered pair in $\sigma$.

\noindent {\bf Orchard, tree-child, and normal networks.} Let $\cN$ be a phylogenetic network.
If $\cN$ has a complete cherry-picking sequence, then $\cN$ is called an {\it orchard network}. Moreover, we say that $\cN$ is a {\it tree-child network} if every non-leaf vertex of $\cN$ has a child that is not a reticulation. To illustrate, the phylogenetic network $\cN_0$ shown in Figure~\ref{fig:orchard-sequence} is orchard but not tree-child. It is well known that the class of  tree-child networks is a proper subclass of the class of orchard networks (see, for example, \cite{bor16, linz19}). Now, let $v$ be a vertex of $\cN$. We say that $v$ has a  {\it tree path} if there exists a directed path $P$ in $\cN$ that starts at $v$ and ends at some leaf such that every non-terminal vertex of $P$ is a tree vertex. The next lemma, which is freely used throughout the paper, is well known and follows from the definition of a tree-child network.

\begin{lemma}
Let $\cN$ be a phylogenetic network. Then $\cN$ is tree-child if and only if every vertex of $\cN$ has a tree path.
\end{lemma}

\noindent Lastly, let $e=(u,v)$ be a reticulation edge of $\cN$. Then $e$ is called a {\it shortcut} if there exists a directed path from $u$ to $v$ in $\cN$ that does not traverse $e$. We say that $\cN$ is a {\it normal network} if it is tree-child and has no shortcuts.

\noindent {\bf Refining and displaying.} 
Let $\cN$ and $\cN'$ be two phylogenetic networks on~$X$. If $\cN$ can be obtained from $\cN'$ by contracting a (possibly empty) subset of the tree edges, then $\cN'$ is a {\em tree vertex refinement} of $\cN$. Furthermore, if $\cN'$ is a binary phylogenetic tree and a tree vertex refinement of $\cN$ (in which case $\cN$ is a phylogenetic tree), then $\cN'$ is referred to as a {\it binary tree refinement} of $\cN$. Turning to reticulation edges, if $\cN$ can be obtained from $\cN'$ by contracting a (possibly empty) subset of the reticulation edges, then $\cN'$ is a {\em reticulation refinement} of $\cN$.

Now, let $\cT$ be a phylogenetic $X'$-tree with $X'\subseteq X$. Then $\cN$ {\it displays}~$\cT$ if there exists a subgraph $\cE_\cT$ of $\cN$ containing its root such that a tree vertex refinement of $\cT$ can be obtained from $\cE_\cT$ by suppressing vertices with in-degree one and out-degree one, and deleting vertices of in-degree zero and out-degree one until no such vertices exist. We refer to $\cE_\cT$ as an {\it embedding} of $\cT$ in $\cN$. Note that $\cT$ may have more than one embedding in~$\cN$. Furthermore, for technical reasons, we require $\cE_\cT$ to contain the root of $\cN$. To ease reading, we view $\cE_\cT$ as a subset of the edge set of $\cN$ and 
say that  $\cE_\cT$ {\it uses} an edge $e$ of $\cN$ if $e$ is an edge of $\cE_\cT$. If $\cP$ is a set of phylogenetic $X$-trees, then $\cN$ {\it displays} $\cP$ if each tree in $\cP$ is displayed by~$\cN$. As an example, in Figure~\ref{fig:orchard-sequence}, $\cP_0$ is the set of phylogenetic $X$-trees displayed by $\cN_0$ with $X=\{1,2,3,4\}$.

\noindent {\bf Minimum hybridisation numbers.} 
Let $\cP$ be a set of phylogenetic $X$-trees, and let $t\ge 2$ be an integer. If there is a $t$-ary tree-child network on $X$ that displays $\cP$, set
$$h^t_{\tc}(\cP)=\min\{h(\cN): \mbox{$\cN$ is a $t$-ary tree-child network on $X$ displaying $\cP$}\}.$$ 
Furthermore, set
$$h_\orch(\cP)=\min\{h(\cN): \mbox{$\cN$ is a orchard network on $X$ displaying $\cP$}\}.$$
We refer to $h^t_\tc(\cP)$ as the {\it minimum $t$-ary tree-child hybridisation number} and to $h_\orch(\cP)$ as the {\it minimum orchard hybridisation number}.

It was shown in~\cite[Corollary 1.4]{linz19} that, for every set $\cP$ of phylogenetic $X$-trees, there exists a tree-child network that displays $\cP$. Since the class of orchard networks is a superclass of the class of tree-child networks, it follows that $h_\orch(\cP)$ is well defined.

We next establish two propositions that allow us to restrict to the classes of $(2, t)$-ary tree-child networks and binary orchard networks when characterising the minimum $t$-ary tree-child hybridisation number and the minimum orchard hybridisation number, respectively. The first proposition shows that if the class $\Theta$ of interest is one of the classes of normal, tree-child, or orchard networks, then no generality is lost by restricting to phylogenetic networks within $\Theta$ whose root and tree vertices have out-degree two. 

\begin{proposition}
Let $\cP$ be a set of phylogenetic $X$-trees, and let
$$\Theta\in \{\text{normal, tree-child, orchard}\}.$$
Suppose that $\cP$ is displayed by a $\Theta$ network~$\cN$ on $X$. Then there exists a $\Theta$ network $\cN’$ on $X$ that is a tree vertex refinement
of $\cN$ such that $\cN'$ displays $\cP$, the root and each tree vertex of $\cN'$ have out-degree two, and $h(\cN)=h(\cN’)$.
\label{binary1}
\end{proposition}

\begin{proof}
Let $\cN$ be a $\Theta$ network that displays $\cP$, and let $\cN^*$ be a phylogenetic network on $X$ that is a tree vertex refinement of $\cN$ such that the root and each tree vertex of $\cN^*$ has out-degree two. Then, by the definition of displaying, $\cN^*$ displays $\cP$. Furthermore, as $v$ is a reticulation in $\cN$ if and only if $v$ is a reticulation in $\cN^*$ and, for such a vertex $v$, we have $d^-_{\cN}(v)=d^-_{\cN^*}(v)$, it follows that $h(\cN)=h(\cN^*)$. Thus it suffices to show that there exists a  tree vertex refinement of $\cN$ whose root and tree vertices have out-degree two and is a $\Theta$ network.

First suppose that $\Theta\in \{\mbox{normal, tree-child}\}$. Let $u$ be a vertex of $\cN$ with out-degree at least three. Observe that $u$ is the root or a tree vertex of $\cN$. Since $\cN$ is tree-child, $u$ is the parent of a tree vertex or a leaf. Let $v$ be such a child vertex of $u$, and let $w\neq v$ be another child vertex of $u$. Let $\cN'$ be the phylogenetic network obtained from $\cN$ by deleting $(u, w)$, subdividing the edge $(u, v)$ with vertex $t$, and adding the edge $(t, w)$. Observe that $t$ is a tree vertex with out-degree two and $\cN'$ is a tree vertex refinement of $\cN$. Since $u$ and $t$ are tree vertices, and $\cN$ is tree-child, it follows that every vertex of $\cN'$ is the parent of a tree vertex or a leaf, and so $\cN'$ is tree-child. If $\cN$ is normal and $\cN'$ is not normal, then, by construction, there is a shortcut $e$ directed into $w$ in $\cN'$. If $e\neq (t, w)$, then there is directed path from the tail vertex of $e$ to $w$ using $(t, w)$ in $\cN'$. But then there is a directed path from the tail vertex of $e$ to $w$ using $(u, w)$ in $\cN$, a contradiction. So $e=(t, w)$. A similar argument shows that $(u, w)$ is a shortcut in $\cN$, another contradiction. Thus if $\cN$ is normal, then $\cN'$ is normal. A routine induction on
$$\sum_{\substack{\text{$u$ is the root or} \\ \text{a tree vertex of $\cN$}}} (d^+(u)-2)$$
now shows that the proposition holds if $\Theta\in \{\mbox{normal, tree-child}\}$.

Now let $\cN_0=\cN$. Suppose that $\cN_0$ is orchard and let $$\sigma=(x_1,y_1),(x_2,y_2),\ldots,(x_s,y_s)$$ be a complete cherry-picking sequence for $\cN_0$. Let $u$ be a  vertex of $\cN_0$ with out-degree $d\geq 3$. As for the normal and tree-child case, $u$ is the root or a tree vertex of $\cN_0$. Since $\sigma$ is complete, there exists an ordered pair $(x_i, y_i)$  in $\sigma$ with $i\in\{1,2,\ldots,s\}$ such that $u$ has out-degree $d$ in $\cN_{i-1}$ and out-degree $d-1$ in $\cN_i$. 
By construction of $\cN_{i-1}$ from $\cN_0$, it follows that there is a directed path $P_x$ from $u$ to $x_i$ and a directed path $P_y$ from $u$ to $y_i$ in $\cN_0$. Let $(u,v_x)$ (resp. $(u,v_y)$) be the first edge on $P_x$ (resp. $P_y$). Furthermore, let $\cN'$ be the phylogenetic network obtained from $\cN$ by deleting $(u, v_x)$, subdividing the edge $(u, v_y)$ with a vertex $t$, and adding the edge $(t, v_x)$.
In $\cN'$, the vertex $t$ is a tree vertex with out-degree two and $\cN'$ is a tree vertex refinement of $\cN$. It now follows
that $\sigma$ is a complete cherry-picking sequence for $\cN'$ in which, instead of 
$(u,x_i)$
being deleted, the edge 
$(t,x_i)$
is deleted, so $\cN'$ is orchard. Another routine induction argument on the sum of the out-degrees of the root and the tree vertices of $\cN$ completes the proof of the proposition.
\end{proof}

\begin{proposition}
Let $\cP$ be a set of phylogenetic $X$-trees, and let $\cN$ be an orchard network on $X$ that displays $\cP$. Then there is a binary orchard network $\cN'$ on $X$ that displays $\cP$ with $h(\cN')=h(\cN)$.
\label{binary}
\end{proposition}

\begin{proof}
By Proposition~\ref{binary1}, we may assume that the root and every tree vertex of $\cN$ have out-degree two. Hence, it suffices to show that there exists a reticulation refinement $\cN'$ of $\cN$ with $h(\cN')=h(\cN)$.  Let $\sigma$ be a complete cherry-picking sequence for $\cN$. Let $v$ be a reticulation of $\cN$ with in-degree at least three and let $u_1, u_2, \ldots, u_k$ denote the parents of $v$ in $\cN$. For some $i\in \{1, 2, \ldots, k\}$, the edge $(u_i, v)$ is deleted 
when reducing the ordered pair $(x_v, x_i)$ in $\sigma$,
where $x_v$ and $x_i$ are descendant leaves of $v$ and $u_i$, respectively. Without loss of generality, we may assume that $(x_v, x_i)$ is the first ordered pair in $\sigma$ that deletes a reticulation edge incident with $v$.
Let $\cN'$ be the phylogenetic network obtained from $\cN$ by deleting $(u_i, v)$, subdividing the edge directed out of $v$ with a new vertex $v'$, and adding the edge $(u_i, v')$. In $\cN'$, the vertex $v'$ is a reticulation. It is now easily checked that, as $\sigma$ is a complete cherry-picking sequence for $\cN$, the sequence obtained from $\sigma$ by replacing $(u_i, v)$ with $(u_i, v')$ is a complete cherry-picking sequence for $\cN'$ in which $(u_i, v')$ is deleted instead of $(u_i, v)$. A routine induction on
$$\sum_{\text{$v$ is a reticulation in $\cN$}} (d^-(v)-2)$$
completes the proof of the proposition.
\end{proof}

%%%%%%%%%%%%%%%%%%%%%%%
\section{Orchard Networks}\label{sec:orchard}
%%%%%%%%%%%%%%%%%%%%%%%

In this section, we characterise {\sc Minimum Hybridisation} in terms of cherry-picking sequences for when $\cP$ is a set of (arbitrary) phylogenetic $X$-trees and $\Theta$ is the class of orchard networks. By Proposition~\ref{binary}, this is equivalent to considering the more restricted class of binary orchard networks. This characterisation necessitates some additional terminology.

Let $\cP$ and $\cQ$ be two sets of phylogenetic $X$-trees with $|\cP|\geq |\cQ|$, and let $(x,y)$ be an ordered pair with $x,y\in X$. We say that $\cP$ and $\cQ$ are {\it a move apart relative to $(x,y)$} if there exists a surjective map $\varphi: \cP\rightarrow \cQ$ such that, for each $\cT\in\cP$, one of the following two conditions holds:
\begin{enumerate}[(i)]
\item If $\{x,y\}$ is not a cherry in $\cT$, then $\cT\cong\varphi(\cT)$.
\item If $\{x,y\}$ is  a cherry in $\cT$, then $\cT|(X-\{x\})\cong \varphi(\cT)|(X-\{x\})$.
\end{enumerate}
\noindent Note that (ii) in particular holds if $\cT\cong \varphi(\cT)$.
 
 Now let $\cP_0$ be a set of  phylogenetic $X$-trees, and let
$$\sigma=(x_1, y_1), (x_2, y_2), \ldots, (x_s, y_s), (x_{s+1}, -)$$
be a sequence of ordered pairs in $X\times (X\cup \{-\})$.
For each $i\in\{1,2,\ldots,s\}$, let $\cP_i$ be a set of phylogenetic trees obtained from $\cP_{i-1}$ in one of the following three ways:
\begin{enumerate}[(OR$1$)]
\item If $\{x_i, y_i\}$ is not a cherry in any tree in $\cP_{i-1}$, then $\cP_i=\cP_{i-1}$.

\item If $\{x_i, y_i\}$ is a cherry in all trees in $\cP_{i-1}$, then $\cP_i$ is obtained from $\cP_{i-1}$ by reducing $(x_i, y_i)$ in each tree in $\cP_{i-1}$.
 
\item If $\{x_i, y_i\}$ is a cherry in at least one tree in $\cP_{i-1}$, then $\cP_i$ is a set of phylogenetic trees such that $\cP_{i-1}$ and $\cP_{i}$ are a move apart relative to $(x_i,y_i)$.
\end{enumerate}
Intuitively, to obtain $\cP_i$ from $\cP_{i-1}$, (OR$2$) deletes leaves of cherries as it is the case for ordinary cherry-picking sequences, while (OR$3$) moves leaves of cherries without picking them. Here, a move can be thought of as a generalised rooted subtree prune and regraft operation that prunes $x_i$ and reattaches it to an edge or vertex. If (OR$3$) is applied in obtaining $\cP_i$ from $\cP_{i-1}$, then it is possible that $\cP_{i-1}$ and $\cP_{i}$ are two disjoint sets of trees. Note that if $\{x_i, y_i\}$ is a cherry in all trees in $\cP_{i-1}$, then either (OR$2$) or (OR$3$) can be applied to obtain $\cP_i$ from $\cP_{i-1}$. This choice is necessary for the proof of Lemma~\ref{l:or2}, one direction of the characterisation. We call $\sigma$ an {\em orchard cherry-picking sequence} for $\cP_0$ if each tree in $\cP_s$ consists of the single vertex $x_{s+1}$. Now, let $\sigma$ be an orchard cherry-picking sequence for $\cP_0$. Then the {\it weight} of $\sigma$, denoted $w(\sigma)$, is the value $s+1-|X|$. Lastly, if $\sigma$ is an orchard cherry-picking sequence for $\cP_0$ of minimum weight over all such sequences for $\cP_0$, then we denote this minimum value by $s_\orch(\cP_0)$ and $\sigma$ is referred to as a {\it minimum orchard cherry-picking sequence} for $\cP_0$. 

Referring back to Figure~\ref{fig:orchard-sequence} and as seen earlier, 
$$\sigma=(2,3),(3,2),(1,2),(3,4),(4,2)$$ 
is a complete cherry-picking sequence for the orchard network $\cN_0$. Now consider the set $\cP_0$ of three phylogenetic trees displayed by $\cN_0$ and shown at the top right of the same figure. The sequence
$$\sigma'=(2,3),(3,2),(1,2),(3,4),(4,2),(2,-)$$
is an orchard cherry-picking sequence for $\cP_0$. To see this, note that $\cP_1$ (resp. $\cP_2$) is obtained from $\cP_0$  (resp. $\cP_1$) by applying (OR$3$), whereas $\cP_i$ for each $i\in\{3,4,5\}$ has been obtained from $\cP_{i-1}$ by applying (OR$2$) and reducing a common cherry in each tree of $\cP_{i-1}$. More specifically, $\cP_0$ and $\cP_1$ (resp. $\cP_1$ and $\cP_2$) are  a move apart relative to $(2,3)$ (resp. $(3,2)$) as verified by the surjection $\varphi(\cT_{0,1})=\varphi(\cT_{0,3})=\cT_{1,1}$ and $\varphi(\cT_{0,2})=\cT_{1,2}$ (resp. $\varphi'(\cT_{1,1})=\varphi'(\cT_{1,2})=\cT_{2,1}$). 

The main result of this section is the following theorem.

\begin{theorem}\label{t:or}
Let $\cP$ be a set of phylogenetic $X$-trees. Then
$$h_\orch(\cP)=s_\orch(\cP).$$
\end{theorem}

\noindent The proof of Theorem~\ref{t:or} is a consequence of the next two lemmas. Note that, for the first lemma, if $\sigma$ is an orchard cherry-picking sequence for a set $\cP$ of phylogenetic $X$-trees, then the subsequence obtained from $\sigma$ by removing those ordered pairs corresponding to applying (OR$1$) is also an orchard cherry-picking sequence for $\cP$.

\begin{lemma}\label{l:or1}
Let $\cP$ be a set of phylogenetic $X$-trees, and let $\sigma$ be an orchard cherry-picking sequence for $\cP$ such that no ordered pair in $\sigma$ corresponds to applying {\rm (OR$1$)}. Then there exists an orchard network~$\cN$ on~$X$ that displays $\cP$ and $w(\sigma)= h(\cN)\geq h_\orch(\cP)$.
\end{lemma}

\begin{proof}
Let
$$\sigma=(x_1, y_1), (x_2, y_2), \ldots, (x_s, y_s), (x_{s+1}, -)$$
be an orchard cherry-picking sequence for $\cP$. We show by induction on $s$ that there exists an orchard network $\cN$ on $X$ that displays $\cP$ with $w(\sigma)=h(\cN)$. 
If $s=0$, then $|X|=1$ and each tree in $\cP$ is the single vertex $x_1$. It follows that the orchard network $\cN$ on $X$ that consists of the single vertex~$x_1$ displays each tree in $\cP$, and so $ w(\sigma)= h(\cN)$. 

Now assume that $s\geq 1$ and that the lemma holds for all sets of  phylogenetic trees on the same leaf set that have an orchard cherry-picking sequence with at most $s$ ordered pairs. Let
$$\sigma'=(x_2, y_2), (x_3, y_3), \ldots, (x_s, y_s), (x_{s+1}, -),$$
and let $\cP'$ be the set of phylogenetic trees obtained from $\cP$ by applying one of (OR$2$) and (OR$3$) relative to $(x_1, y_1)$. Observe that the leaf set of each tree in $\cP'$ is $X-\{x_1\}$ if (OR$2$) is applied and $X$ if (OR$3$) is applied. 
Since $\sigma$ is an orchard cherry-picking sequence for $\cP$, it follows that $\sigma'$ is such a sequence for $\cP'$. In turn, by the induction assumption, there exists an orchard network $\cN'$ that displays $\cP'$ with $w(\sigma')= h(\cN')$ and where the leaf set of $\cN'$ is the same as the leaf set of each tree in $\cP'$. 
We complete the proof of the lemma by distinguishing two cases.

First, suppose that (OR$2$) is applied in obtaining $\cP'$ from $\cP$, so that $(x_1,y_1)$ is reduced in each tree in $\cP$.
Since the leaf set of each tree in $\cP'$ is $X-\{x_1\}$, the leaf set of $\cN'$ is $X-\{x_1\}$. Now let $\cN$ be the phylogenetic network on $X$ obtained from $\cN'$ by subdividing the pendant edge incident with $y_1$ with a new vertex $v$ and adding a new edge $(v, x_1)$. Since $(x_1, y_1)$ is a cherry in $\cN$, and $\cN'$ is orchard, it follows that $\cN$ is orchard. Also, as $\cN'$ displays $\cP'$ and each tree in $\cP$ has cherry $\{x_1,y_1\}$, it follows that $\cN$ displays~$\cP$ and $h(\cN)=h(\cN')$. Moreover, since $w(\sigma)=w(\sigma')$, we have
$$w(\sigma)=w(\sigma')= h(\cN')=h(\cN).$$

Second, suppose that (OR$3$) is applied in obtaining $\cP'$ from $\cP$, so that $\cP$ and $\cP'$ are a move apart relative to $(x_1,y_1)$. Since the leaf set of each tree in $\cP'$ is $X$, the leaf set of $\cN'$ is $X$. Now let $\cN$ be the phylogenetic network obtained from $\cN'$ by subdividing the pendant edge directed into $y_1$ (resp.\ $x_1$) with a new vertex $u$ (resp.\ $v$) and adding a new edge $(u, v)$. Since $\cN'$ is orchard, and $(x_1,y_1)$ is a reticulated cherry in $\cN$, it follows that $\cN$ is orchard.  Let $\cT$ be a tree in $\cP$. Since $\cP$ and $\cP'$ are a move apart relative to $(x_1, y_1)$, there exists a tree $\cT'$ in $\cP'$ such that $\cT'|(X-\{x_1\})\cong \cT|(X-\{x_1\})$. If $\cT\cong\cT'$, then $\cN$ clearly displays $\cT$ because $\cN'$ does. On the other hand, if $\cT\not\cong\cT'$, then $(x_1,y_1)$ is a cherry of $\cT$ because $\cP$ and $\cP'$ are a move apart relative to $(x_1,y_1)$. As $\cN'$ displays  $\cT'$ and $(x_1,y_1)$ is a reticulated cherry in $\cN$, it now follows that $\cN$ displays $\cT$.
Moreover, with $w(\sigma)=w(\sigma')+1$ and $h(\cN)=h(\cN')+1$, it now follows that
$$w(\sigma)=w(\sigma')+1= h(\cN')+1=h(\cN).$$
Combining both cases and noting that $h(\cN)\geq h_{\rm or}(\cP)$ establishes the lemma.
\end{proof}

\begin{lemma}\label{l:or2}
Let $\cP$ be a  set of phylogenetic $X$-trees, and let $\cN$ be an orchard network on $X$ that displays $\cP$. Then there exists an orchard cherry-picking sequence $\sigma$ for $\cP$ such that $h(\cN)= w(\sigma)\geq s_{\rm or}(\cP)$. 
\end{lemma}

\begin{proof}
By Proposition~\ref{binary}, we may assume that $\cN$ is binary. Let
$$\sigma_\cN=(x_1, y_1), (x_2, y_2), \ldots, (x_s, y_s)$$
be a complete cherry-picking sequence for $\cN$ with $s\geq 0$. Since $\cN$ is orchard, $\sigma_\cN$ exists.  Moreover, let 
$$\sigma=(x_1, y_1), (x_2, y_2), \ldots, (x_s, y_s), (x_{s+1}, -),$$ 
where $x_{s+1}$ is the single leaf in the phylogenetic network obtained from $\cN$ by reducing $(x_1, y_1), (x_2, y_2), \ldots, (x_s, y_s)$ in order. We use induction on $s$  to show that $\sigma$ is an orchard cherry-picking sequence for $\cP$ with $h(\cN)=w(\sigma)$. 
If $s=0$, then $\cN$ consists of the single vertex $x_1$. Since $\cN$ displays $\cP$, each tree in $\cP$ also consists of the single vertex $x_1$, and so $h(\cN)=w(\sigma)$.

Now assume that $s\geq 1$ and that if $\mathcal M$ is an orchard network on $Z$ displaying a set $\mathcal Q$ of phylogenetic $Z$-trees and $\mathcal M$ has a complete cherry-picking sequence $\tau_{\mathcal M}$ of length at most $s-1$, then the sequence obtained from $\tau_{\mathcal M}$ by appending the ordered pair of the form $(\ast, -)$, where $\ast$ represents the remaining leaf when $\tau_{\mathcal M}$ is applied to $\mathcal M$ is an orchard cherry-picking sequence for $\mathcal Q$ and $h(\mathcal M)=w(\tau_{\mathcal M})$. 
Let $\cN'$ be the binary orchard network obtained from $\cN$ by reducing $(x_1, y_1)$. By definition of $\sigma_\cN$, observe that $\cN'$ has either one leaf less than $\cN$ or $h(\cN')=h(\cN)-1$. Moreover, as $\sigma$ is a complete cherry-picking sequence for $\cN$, it follows that $(x_2, y_2), (x_3, y_3), \ldots, (x_s, y_s)$ is such a sequence for $\cN'$. Let 
$$\sigma'=(x_2, y_2), (x_3, y_3), \ldots, (x_s, y_s), (x_{s+1}, -).$$
We next consider two cases depending on whether $(x_1, y_1)$ reduces a cherry or a reticulated cherry in $\cN$ to obtain $\cN'$.

First, assume that $\{x_1,y_1\}$ is a cherry in $\cN$. Then the leaf set of $\cN'$ is $X-\{x_1\}$ and $h(\cN')=h(\cN)$. Since each phylogenetic $X$-tree displayed by $\cN$ has $\{x_1, y_1\}$ as a cherry, it follows that each tree in $\cP$ has $\{x_1, y_1\}$ as a cherry. Let $\cP'$ be obtained from $\cP$ by reducing $(x_1,y_1)$ in each tree. As $\cN$ displays~$\cP$, we have that $\cN'$ displays $\cP'$. It now follows by the induction assumption that $\sigma'$ is an orchard cherry-picking sequence for $\cP'$ with $h(\cN')=w(\sigma')$. Moreover, since $\cP'$ can be obtained from $\cP$ by applying (OR$2$), $\sigma$ is an orchard cherry-picking sequence for $\cP$ with $w(\sigma)=w(\sigma')$. Thus
$$h(\cN)=h(\cN')=w(\sigma')=w(\sigma).$$

Second, assume that $(x_1,y_1)$ is a reticulated cherry in $\cN$. Then the leaf set of $\cN'$ is $X$ and $h(\cN')+1=h(\cN)$. Let $e$ be the reticulation edge in~$\cN$ that has been deleted in obtaining $\cN'$ from $\cN$. Now obtain a set of phylogenetic $X$-trees $\cP'$ from $\cP$ by applying one of the following for each tree $\cT$ in $\cP$: 
\begin{enumerate}[(i)]
\item If $\{x_1, y_1\}$ is not a cherry in $\cT$, then add $\cT$ to $\cP'$. 
\item If  $\{x_1,y_1\}$ is a cherry in $\cT$ and there exists an embedding of $\cT$ in $\cN$ that does not use $e$, then add $\cT$ to $\cP'$.
\item If neither (i) nor (ii) applies, then $\{x_1, y_1\}$ is a cherry in $\cT$ and every embedding of $\cT$ in $\cN$ uses $e$. 
We construct a phylogenetic $X$-tree $\cT'$ from $\cT$, which will be added to $\cP'$, such that $x_1$ is relocated to allow an embedding of $\cT'$ in $\cN$ that does not use $e$ while keeping $\cP$ and $\cP'$ a move apart relative to $(x_1,y_1)$.
Let $\cE_\cT$ be  an embedding of $\cT$ in $\cN$, and let $P= v_1, v_2, \ldots, v_k$ be a directed path in $\cN$ not using $e$ such that $v_k$ is the parent of $x_1$, $v_1\neq v_k$, and 
$v_1$ and $v_k$ are the only vertices on $P$ that are incident with an edge in $\cE_\cT$. 
(Intuitively, $P$ adjoins $x_1$ to the embedding of $\cT|(X-\{x_1\})$ induced by $\cE_{\cT}$ without using $e$.) By definition, $\cE_\cT$ contains at least one edge that is incident with the root of $\cN$ and the pendant edge that is directed into $x_1$. Thus $P$ is well defined. Now consider the set of edges
$$\cE=\big(\cE_\cT-\{e\}\big)\cup \big\{(v_1,v_2),(v_2,v_3),\ldots,(v_{k-1},v_k)\big\}.$$ 
Let $\cS'$ be the binary phylogenetic $X$-tree that can be obtained from $\cE$ by suppressing vertices with in-degree one and out-degree one, and deleting vertices with in-degree zero and out-degree one until no such vertices exist. That is, $\cE$ is an embedding of $\cS'$ in $\cN$. By construction, it follows that $\cS'|(X-\{x_1\})$ is a binary tree refinement of $\cT|(X-\{x_1\})$.

We next detail the two-step construction to obtain $\cT'$ from $\cT$ that will be added to $\cP'$. First obtain a tree $\cT^*$ from $\cT$ by adding a new edge $(r,\rho)$ that is directed into the root $\rho$ of $\cT$. Let $Y$ be the set of leaf descendants of the parent of $x_1$ in $\cS'$. Note that $|Y|\geq 2$. Furthermore, let $v$ be the unique vertex in $\cT^*$ such that the set of leaf descendants of $v$ contains $Y-\{x_1\}$ and no descendant of $v$ has this property. The set of leaf descendants of $\rho$ contains $Y-\{x_1\}$, so such a vertex exists. Second obtain a phylogenetic $X$-tree $\cT'$ from $\cT^*$ by deleting~$x_1$, suppressing the resulting vertex of in-degree one and out-degree one,
and adding a new edge $(v, x_1)$, and deleting $r$. 
This completes the construction. It now follows that $\cS'$ is a binary tree refinement of $\cT'$ and $\cT'|(X-\{x_1\})\cong \cT|(X-\{x_1\})$. Finally, add $\cT'$ to $\cP'$.
\end{enumerate}
By construction, each tree in $\cP'$ is displayed by $\cN$. Moreover, since each tree in $\cP'$ has an embedding in $\cN$ that does not use $e$, it follows that $\cN'$ displays $\cP'$. Thus, by the induction assumption, $\sigma'$ is an orchard cherry-picking sequence for $\cP'$ with $h(\cN')=w(\sigma')$. Moreover, by the construction detailed in (i)--(iii), $\cP$ and $\cP'$ are a move apart relative to $(x_1,y_1)$, which implies that $\cP'$ can be obtained from $\cP$ by applying (OR$1$) or (OR$3$). In turn, $\sigma$ is an orchard cherry-picking sequence for $\cP$ with $w(\sigma)=w(\sigma')+1$. Thus
$$h(\cN)=h(\cN')+1=w(\sigma')+1=w(\sigma).$$
Since $w(\sigma)\geq s_{\rm or}(\cP)$, the lemma now follows.
\end{proof}

\noindent {\it Proof of Theorem~\ref{t:or}.}
Choosing $\sigma$ to be an orchard cherry-picking sequence for $\cP$ with $w(\sigma)=s_{\rm or}(\cP)$ in the statement of Lemma~\ref{l:or1}, and choosing $\cN$ to be an orchard network that displays $\cP$  such that $h(\cN)=h_\orch(\cP)$ in the statement of Lemma~\ref{l:or2} establishes Theorem~\ref{t:or}.
\qed

We finish this section with an observation on the definition of an orchard cherry-picking sequence. By inspecting the proofs of Lemmas~\ref{l:or1} and~\ref{l:or2}, we see that each orchard cherry-picking sequence for a set of phylogenetic trees $\cP$ can be used to reconstruct an orchard network that displays $\cP$ and, reversely, each complete cherry-picking sequence of an orchard network that displays $\cP$ is essentially an orchard cherry-picking sequence for $\cP$. It may be tempting to conjecture that a cherry-picking sequence for a set of phylogenetic trees $\cP$ with the goal of characterising $h_\orch(\cP)$ simply needs to allow for repeated reductions of cherries in trees of $\cP$ until all trees in $\cP$ have been reduced to the same single leaf. Such a definition would be a natural analog to the reduction of cherries and reticulated cherries in an orchard network. To give a taste of the insufficiency of such an approach, observe that $\sigma'=(2,3),(3,2),(1,2),(3,4),(4,2),(2,-)$, which we have seen earlier is an orchard cherry-picking sequence for the set $\cP_0$ of phylogenetic trees shown in Figure~\ref{fig:orchard-sequence}, is not a valid sequence for $\cP_0$ under a simplified definition that only allows for the reduction of cherries in each step. In particular,  after reducing $(2,3)$ and $(3,2)$, there remains at least one phylogenetic tree that does not have $\{1,2\}$ as a cherry. It follows that $\sigma'$ does not fully reduce each tree in $\cP_0$ to a single vertex labelled $2$ because $1$ is the first coordinate of only one ordered pair in $\sigma'$.

%%%%%%%%%%%%%%%%%%%%%%%%%
\section{$t$-ary Tree-Child Networks}\label{sec:t-ary}
%%%%%%%%%%%%%%%%%%%%%%%%%

Throughout the section, let $t\ge 2$ be a positive integer. In this section, we characterise, in terms of cherry-picking sequences, {\sc Minimum Hybridisation} for when $\cP$ is a set of phylogenetic $X$-trees and $\Theta$ is the class of $t$-ary tree-child networks, that is the class of tree-child networks whose reticulations have in-degree at most $t$.
By Proposition~\ref{binary1}, this is equivalent to considering the more restricted class of $(2, t)$-ary tree-child networks. We start with some additional definitions.

Let $\cP$ be a set of phylogenetic $X$-trees, and let
$$\sigma=(x_1, y_1), (x_2, y_2), \ldots, (x_s, y_s), (x_{s+1}, -)$$
be a sequence of ordered pairs in $X\times (X\cup \{-\})$ such that
the property
\begin{enumerate}[(TC$1$)]
\item $x_i\not\in \{y_{i+1}, y_{i+2}, \ldots, y_s\}$ for all $i\in \{1, 2, \ldots, s\}$
\end{enumerate}
is satisfied. Set $\cP_0=\cP$ and, for all $i\in \{1, 2, \ldots, s\}$, set $\cP_i$ to be the set of  phylogenetic trees obtained from $\cP_{i-1}$ by reducing $(x_i, y_i)$ in each tree in $\cP_{i-1}$ that has cherry $\{x_i, y_i\}$. If each tree in $\cP_s$ consists of the single vertex $x_{s+1}$, we call $\sigma$ a {\em tree-child cherry-picking sequence} for $\cP$. This definition was first introduced in~\cite{linz19}, where it was used to characterise the (ordinary) tree-child hybridisation number for which there is no restriction on the in-degree of a reticulation. Now suppose that $\sigma$ is a tree-child cherry-picking sequence for $\cP$. If, in addition to (TC$1$), $\sigma$ also satisfies the property
\begin{enumerate}[(TC$2$)]
\item for each $x\in X$, there are at most $t$ ordered pairs in $\sigma$ in which $x$ appears as the first coordinate,
\end{enumerate}
then we call $\sigma$ a {\it $t$-ary tree-child cherry-picking sequence} for $\cP$, in which case the {\it weight} of $\sigma$, denoted $w(\sigma)$, is the value $s+1-|X|$.
Lastly, if $\sigma$ is a $t$-ary  tree-child cherry-picking sequence for $\cP$ of minimum weight over all such sequences for $\cP$, then we denote this minimum value by $s^t_\tc(\cP)$ and $\sigma$ is referred to as a {\it minimum $t$-ary  tree-child cherry-picking sequence} for $\cP$. 

The main result of this section is the following theorem.

\begin{theorem}\label{t:tc}
Let $t\ge 2$ be an integer and let $\cP$ be a set of phylogenetic $X$-trees. If there is a $t$-ary tree-child network that displays $\cP$, then
$$h^t_\tc(\cP)=s^t_\tc(\cP).$$
\end{theorem}

If there is no restriction on the in-degree of a reticulation, then every set of phylogenetic $X$-trees can be displayed by a tree-child network on $X$ whose root and tree vertices have out-degree two~\cite[Theorem 1.3]{linz19}. However, for integers $t\ge 2$, this result does not extend to $t$-ary tree-child networks. 
The next lemma gives a sufficient but not necessary condition for when a set of phylogenetic trees cannot be displayed by a $(2, t)$-ary tree-child network. 

\begin{lemma}
Let $t\ge 2$ be an integer, and let $\cP$ be a collection of binary phylogenetic $X$-trees. If $|\cP|>t^{|X|-1}$, then $\cP$ is not displayed by any $(2, t)$-ary tree-child network on $X$.
\label{bound}
\end{lemma}

\begin{proof}
Let $\cN$ be a $(2, t)$-ary tree-child network on $X$. Since $\cN$ is tree-child, the root and each reticulation of $\cN$ has a tree path to a leaf. Moreover, these trees paths are vertex disjoint. Thus $\cN$ has at most $|X|-1$ reticulations, and so $\cN$ displays at most $t^{|X|-1}$ binary phylogenetic $X$-trees.
\end{proof}

\noindent By a result of Schr\"{o}der~\cite{sch70}, the number of (rooted) binary phylogenetic $X$-trees is
$$1\times 3\times 5\times \cdots\times (2|X|-3),$$
and so, for all $|X|\geq 4$, the total number of binary phylogenetic $X$-trees is greater than the number of trees displayed by a binary tree-child network with $|X|-1$ reticulations. More generally, by Lemma~\ref{bound}, there exists an integer $n$ such that the number of binary phylogenetic trees on $n$ leaves is greater than the number of trees displayed by a $(2, t)$-ary tree-child network with $n$ leaves and $n-1$ reticulations.
To highlight this further and as an application of Theorem~\ref{t:tc}, we show that there exist three binary phylogenetic trees on four leaves that are not displayed by a binary tree-child network at the end of this section.

Towards a proof of Theorem~\ref{t:tc}, we next state a lemma (Lemma~\ref{tccp1} that is essentially~\cite[Lemma 3.1]{linz19}. In reference to (TP) in the statement of Lemma~\ref{tccp1}, the statement of~\cite[Lemma~3.1]{linz19} is slightly weaker in that it says if $u$ and $u'$ are parents of a reticulation $v$, then $\sigma$ contains $(x_v, x_u)$ and $(x'_v, x_{u'})$, where $x_u$ and $x_{u'}$ are leaves at the end of tree paths starting at $u$ and $u'$, respectively, and $x_v$ and $x'_v$ are leaves at the end of tree paths starting at $v$. In particular, it does not say that $x_v=x'_v$. However, the proof of~\cite[Lemma~3.1]{linz19} without any modification give us this if (TP) as it is written in the statement of Lemma~\ref{tccp1} is part of the induction assumption in the inductive proof of~\cite[Lemma~3.1]{linz19}.

\begin{lemma}
Let $\cP$ be a set of  phylogenetic $X$-trees. Let $\sigma$ be a tree-child cherry-picking sequence for $\cP$. Then there exists a tree-child network $\cN$ on $X$ whose root and tree vertices have out-degree two that displays $\cP$ with $h(\cN)\le w(\sigma)$ and satisfies the following property:

\begin{enumerate}[{\rm (TP)}]
\item If $u$ and $u'$ are tree vertices in $\cN$ and both $u$ and $u'$ are parents of a reticulation $v$, then there are leaves $x_u$, $x_{u'}$, and $x_v$ at the end of tree paths starting at $u$, $u'$, and $v$, respectively, such that $(x_v, x_u)$ and $(x_v, x_{u'})$ are elements in $\sigma$.
\end{enumerate}
\label{tccp1}
\end{lemma}

The next two lemmas establish the two directions of Theorem~\ref{t:tc}.

\begin{lemma}\label{l:one}
Let $t\ge 2$ be an  integer, and let $\cP$ be a set of phylogenetic $X$-trees. Suppose that there exists a $t$-ary tree-child cherry-picking sequence~$\sigma$ for $\cP$. Then there exists a $(2, t)$-ary tree-child network $\cN$ on $X$ that displays~$\cP$ with $h(\cN) \leq w(\sigma)$.
\end{lemma}

\begin{proof}
By Lemma~\ref{tccp1}, there exists a tree-child network $\cN$ on $X$ whose root and tree vertices have out-degree two that displays $\cP$ with $h(\cN)\leq w(\sigma)$ and satisfies (TP). If $\cN$ is not $(2, t)$-ary, then there exists a reticulation $v$ in $\cN$ whose in-degree is at least $t+1$. Let $(u_1, v), (u_2, v), \ldots, (u_{t+1}, v)$ be edges in $\cN$ that are directed into $v$. Since $\cN$ is tree-child, each of $u_1, u_2, \ldots, u_{t+1}$ is a tree vertex. Since $\cN$ satisfies (TP) in the statement of Lemma~\ref{tccp1}, there exist (not necessarily distinct) leaves $x_{u_1}, x_{u_2}, \ldots, x_{u_{t+1}}$, and $x_v$ 
at the end of tree paths starting at $u_1, u_2, \ldots, u_{t+1}$, and $v$, respectively, such that
$$(x_v, x_{u_1}), (x_v, x_{u_2}), \ldots, (x_v, x_{u_{t+1}})$$ 
are $t+1$ ordered pairs in $\sigma$. But then $\sigma$ is not a $t$-ary tree-child cherry-picking sequence because it does not satisfy (TC2), a contradiction. Hence $\cN$ is a $(2, t)$-ary tree-child network, which completes the proof of the lemma.
\end{proof}

Let $\cN$ be a tree-child network on $X$ with root $\rho$ whose root and tree vertices have out-degree two. Let $v_1, v_2, \ldots, v_r$ denote the reticulations of~$\cN$, and let $\ell_{\rho}, \ell_1, \ell_2, \ldots, \ell_r$ denote the leaves at the end of a tree path starting at $\rho, v_1, v_2, \ldots, v_r$, respectively.  For each $j\in\{1,2,\ldots,r\}$, we say that $\ell_j$ {\it verifies} $v_j$. The following algorithm {\sc Construct Sequence}, which was first published in~\cite{linz19}, constructs a sequence $\sigma$ of ordered pairs in $X\times (X\cup \{-\})$ from $\cN$. It was shown in~\cite[Lemma 3.4]{linz19} that $\sigma$ is a tree-child cherry-picking sequence for every set of phylogenetic $X$-trees that is displayed by~$\cN$. After stating the algorithm, we show that $\sigma$ is in fact a $t$-ary tree-child cherry-picking sequence if $\cN$ is a $(2, t)$-ary tree-child network on $X$.

\noindent{\sc Construct Sequence} \\
\noindent{\bf Input.} A tree-child network $\cN$ on $X$ whose root and tree vertices have out-degree two, and a set $\cP$ of phylogenetic $X$-trees displayed by $\cN$.\\
\noindent {\bf Output.} A tree-child cherry-picking sequence for $\cP$.
\begin{enumerate}[{\bf Step 1.}]
\item Set $\cN_0=\cN$ and $\sigma_0$ to be the empty sequence. Set $i=1$.

\item \label{step:loop} If $\cN_{i-1}$ consists of a single leaf $x_i$, then set $\sigma_i$ to be the concatenation of $\sigma_{i-1}$ and $(x_i, -)$, and return $\sigma_i$.

\item \label{step:cherry} If $\cN_{i-1}$ has a cherry $\{x_i, y_i\}$, then
\begin{enumerate}[{\bf (a)}]
\item \label{step:3a} If $x_i$ equates to $\ell_j$ for some $j\in \{1, 2, \ldots, r\}$ and $v_j$ is not a reticulation in $\cN_{i-1}$, then set $\sigma_i$ to be the concatenation of $\sigma_{i-1}$ and $(x_i, y_i)$.

\item \label{3b} If $y_i$ equates to $\ell_j$ for some $j\in \{1, 2, \ldots, r\}$ and $v_j$ is not a reticulation in $\cN_{i-1}$, then set $\sigma_i$ to be the concatenation of $\sigma_{i-1}$ and $(y_i, x_i)$.

\item \label{3c} If neither $x_i$ nor $y_i$ equates to $\ell_j$ for some $j\in \{1, 2, \ldots, r\}$, then set $\sigma_i$ to be the concatenation of $\sigma_{i-1}$ and $(x_i, y_i)$.

\item Set $\cN_i$ to be the tree-child network obtained from $\cN_{i-1}$ by reducing the cherry $(x_i, y_i)$ if Step~\ref{step:3a} or~\ref{3c} is applied, and by reducing the cherry $(y_i,x_i)$ if Step~\ref{3b} is applied.

\item Increase $i$ by one and go to Step~\ref{step:loop}.
\end{enumerate}

\item Else, $\cN_{i-1}$ has a reticulated cherry $(x_i, y_i)$.
\begin{enumerate}[{\bf (a)}]
\item \label{step:4a}Set $\sigma_i$ to be the concatenation of $\sigma_{i-1}$ and $(x_i, y_i)$.

\item Set $\cN_i$ to be the tree-child network obtained from $\cN_{i-1}$ by reducing the reticulated cherry $(x_i, y_i)$.

\item Increase $i$ by one and go to Step~\ref{step:loop}.
\end{enumerate}
\end{enumerate}

\begin{lemma}\label{l:two}
Let $t\ge 2$ be an integer, and let $\cP$ be a set of phylogenetic $X$-trees. Suppose that there exists a $(2, t)$-ary tree-child network $\cN$ on $X$ that displays $\cP$. Then there exists a $t$-ary tree-child cherry-picking sequence $\sigma$ for $\cP$ with $w(\sigma) \leq h(\cN)$.
\end{lemma}

\begin{proof}
Let $\sigma=(x_1,y_1),(x_2,y_2),\ldots,(x_{s},y_{s}),(x_{s+1},-)$ be the sequence of ordered pairs in $X\times (X\cup \{-\})$  that is obtained from applying {\sc Construct Sequence} to $\cN$. It immediately follows from~\cite[Lemma 3.4]{linz19} that  {\sc Construct Sequence} always terminates and returns a tree-child cherry-picking sequence $\sigma$ for $\cP$ with $ w(\sigma)\leq h(\cN)$.  

To complete the proof, we show that $\sigma$ also satisfies (TC2), thereby establishing that $\sigma$ is a $t$-ary tree-child cherry-picking sequence for $\cP$. Towards a contradiction, assume that $\sigma$ contains $t+1$ ordered pairs
$$(x_{i_1},y_{i_1}),(x_{i_2},y_{i_2}),\ldots ,(x_{i_{t+1}},y_{i_{t+1}})$$ 
such that $x_{i_1}=x_{i_2}=\cdots=x_{i_{t+1}}$ and $i_1<i_2<\cdots <i_{t+1}$. 
By inspecting  Steps~\ref{step:3a}, \ref{3b}, \ref{3c}, and~\ref{step:4a} of {\sc Construct Sequence}, we observe that, if two ordered pairs of $\sigma$ have the same first coordinate, say $x_j$, then there exists a reticulation $v$ in $\cN$ such that $x_j$ is a leaf at the end of a tree path starting at $v$ that verifies $v$. Since $x_{i_1}=x_{i_2}=\cdots=x_{i_{t+1}}$, it now follows that, for each $j\in\{i_1, i_2, \ldots, i_t\}$, the ordered pair $(x_j, y_j)$ is a reticulated cherry in $\cN_{j-1}$ whose reticulation is $v$; thereby contradicting that $v$ has in-degree at most $t$ in $\cN$. This completes the proof of the lemma. 
\end{proof}

We now complete the proof of Theorem~\ref{t:tc} by combining Lemmas~\ref{l:one} and~\ref{l:two}.

\begin{proof}[Proof of Theorem~\ref{t:tc}]
First observe that Lemma~\ref{l:one} holds for a $t$-ary tree-child cherry-picking sequence $\sigma$ with $w(\sigma)=s^t_\tc(\cP)$ and Lemma~\ref{l:two} holds for a $(2, t)$-ary tree-child network $\cN$ that displays $\cP$ and $h(\cN)=h^t_\tc(\cN)$. The result now follows by combining Lemmas~\ref{l:one} and ~\ref{l:two} with Proposition~\ref{binary1}.
\end{proof}

\noindent While it is well known that any two phylogenetic $X$-trees can be displayed by a binary tree-child network on $X$~\cite{bar05,hum13}, the next corollary shows that there exist sets of three phylogenetic $X$-trees that cannot be displayed by such a network.

\begin{figure}[t]
\centering
\scalebox{1.2}{
\begin{picture}(0,0)%
\includegraphics{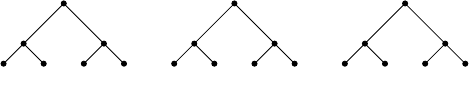}%
\end{picture}%
\setlength{\unitlength}{3522sp}%
\begin{picture}(4202,802)(1410,-4072)
\put(5581,-4021){\makebox(0,0)[b]{\smash{\fontsize{7}{8.4}\usefont{T1}{ptm}{m}{n}$3$}}}
\put(1441,-4021){\makebox(0,0)[b]{\smash{\fontsize{7}{8.4}\usefont{T1}{ptm}{m}{n}$1$}}}
\put(1801,-4021){\makebox(0,0)[b]{\smash{\fontsize{7}{8.4}\usefont{T1}{ptm}{m}{n}$2$}}}
\put(2161,-4021){\makebox(0,0)[b]{\smash{\fontsize{7}{8.4}\usefont{T1}{ptm}{m}{n}$3$}}}
\put(2521,-4021){\makebox(0,0)[b]{\smash{\fontsize{7}{8.4}\usefont{T1}{ptm}{m}{n}$4$}}}
\put(2971,-4021){\makebox(0,0)[b]{\smash{\fontsize{7}{8.4}\usefont{T1}{ptm}{m}{n}$1$}}}
\put(3331,-4021){\makebox(0,0)[b]{\smash{\fontsize{7}{8.4}\usefont{T1}{ptm}{m}{n}$3$}}}
\put(3691,-4021){\makebox(0,0)[b]{\smash{\fontsize{7}{8.4}\usefont{T1}{ptm}{m}{n}$2$}}}
\put(4051,-4021){\makebox(0,0)[b]{\smash{\fontsize{7}{8.4}\usefont{T1}{ptm}{m}{n}$4$}}}
\put(4501,-4021){\makebox(0,0)[b]{\smash{\fontsize{7}{8.4}\usefont{T1}{ptm}{m}{n}$1$}}}
\put(4861,-4021){\makebox(0,0)[b]{\smash{\fontsize{7}{8.4}\usefont{T1}{ptm}{m}{n}$4$}}}
\put(5221,-4021){\makebox(0,0)[b]{\smash{\fontsize{7}{8.4}\usefont{T1}{ptm}{m}{n}$2$}}}
\end{picture}%
}
\caption{The three phylogenetic trees $\cT_1$, $\cT_2$, and $\cT_3$ that are used in the proof of Corollary~\ref{l:no-instance}.} 
\label{fig:three-trees}
\end{figure}

\begin{corollary}\label{l:no-instance}
Let $\cT_1$, $\cT_2$, and $\cT_3$ be the three phylogenetic $X$-trees shown in Figure~\ref{fig:three-trees}. Then there exists no binary tree-child network that displays $\cP=\{\cT_1,\cT_2,\cT_3\}$. 
\end{corollary}

\begin{proof}
Intuitively, the corollary holds because each leaf is in three distinct cherries, one cherry in each of $\cT_1$, $\cT_2$, and $\cT_3$. Furthermore, regardless of which leaf is deleted first by picking a cherry it has to be deleted two more times by picking two distinct cherries.  We next make this precise. Towards a contradiction, assume that there exists a binary tree-child network that displays $\cP$. Then, by Theorem~\ref{t:tc}, there exists a $2$-ary tree-child cherry-picking sequence $\sigma$ for $\cP$. Let $(x, y)$ be the first ordered pair of $\sigma$, where $x, y\in \{1, 2, 3, 4\}$. Furthermore, for each $i\in\{1,2,3\}$, let $\cT_i'\cong\cT_i$ if $\cT_i$ does not have a cherry $\{x,y\}$ and let $\cT_i'$ be the phylogenetic tree obtained from $\cT_i$ by reducing $(x,y)$ if $\cT_i$ has a cherry $\{x,y\}$. Lastly, let $\cP_1=\{\cT_1',\cT_2',\cT_3'\}$.
By construction $\cP_1$ contains two distinct trees $\cT'_i$ and $\cT'_{j}$ with $i,j\in \{1,2,3\}$ such that $\{x,z\}$ is a cherry in $\cT'_{i}$ and $\{x,z'\}$ is a cherry in $\cT'_{j}$ with $z\ne z'$ and $z, z'\in \{1,2 , 3, 4\}-\{x\}$. Since $\sigma$ satisfies (TC$1$), it follows that
$$(x, y), (x, z), (x, z')$$
or
$$(x, y), (x, z'), (x, z)$$
is a subsequence of $\sigma$, thereby contradicting that $\sigma$ satisfies (TC$2$).
\end{proof}

Let $\cP$ be a set of phylogenetic $X$-trees. We complete this section by briefly considering the {\it minimum $t$-ary orchard hybridisation number} $h^t_{\orch}(\cP)$ and the {\it minimum $t$-ary normal hybridisation number} $h^t_{\n}(\cP)$ that are analogs of the {\it minimum $t$-ary tree-child hybridisation number} for the class of orchard and normal networks, respectively. First, it follows from Proposition~\ref{binary} that $h^t_{\orch}(\cP)=h^2_{\orch}(\cP)$ for any integer $t\geq 2$. Second, Proposition~\ref{binary1} shows that no generality is lost by restricting to  normal networks whose root and tree vertices have out-degree two when characterising the minimum normal hybridisation number (and there is no restriction on the in-degrees of a reticulation). Such a characterisation is given in~\cite{bor26} in terms of ``normal'' cherry-picking sequences. From the proof in their paper, it follows that by adding (TC$2$) to the definition of a normal cherry-picking sequence, we obtain a characterisation of $h^t_{\n}(\cP)$ for any integer $t\geq 2$. We omit a formal proof, but note that it follows a strategy analogous to what we have presented earlier in this section to characterise~$h^t_{\tc}(\cP)$. In particular, we have the following theorem.

\begin{theorem}
Let $t\ge 2$ be an integer and let $\cP$ be a set of phylogenetic $X$-trees. If there is a $t$-ary normal network that displays $\cP$, then
$$h^t_{\rm n}(\cP)=s^t_{\rm n}(\cP),$$
where $s^t_{\rm n}(\cP)$ is the analogue of $s^t_{\rm tc}(\cP)$ for the weight of a minimum $t$-ary normal cherry-picking sequence for $\cP$.
\end{theorem}

\end{document}